\documentclass[12pt]{article}
\usepackage[utf8]{inputenc}
\usepackage{color}
\usepackage{float}
\usepackage{amsmath}
\usepackage{graphicx}
\usepackage[a4paper]{geometry}
\usepackage{setspace}
\usepackage[authoryear]{natbib}
\makeatletter

\newcommand{\Rmnum}[1]{\mathrm{\expandafter\@slowromancap\romannumeral #1@}}



\usepackage{subcaption}
\usepackage{amsfonts}
\usepackage{amssymb}
\usepackage{bm}
\usepackage{adjustbox}
\usepackage{multirow}
\usepackage{makecell}
\usepackage{booktabs}
\usepackage{svg}
\usepackage{xcolor}
\usepackage{tabularx}
\usepackage{cellspace}

\title{Pathway-Dependent Energy Cost--Coherence Relation in Quantum Autonomous Oscillator}

\author{
Mingrui Zhao$^{1,2}$ and
Zhonghuai Hou$^{1,2}$\thanks{Corresponding author: \texttt{hzhlj@ustc.edu.cn}}\\[8pt]
\normalsize $^{1}$Hefei National Research Center for Physical Sciences at the Microscale,\\
\normalsize University of Science and Technology of China, Hefei, Anhui 230026, China\\[6pt]
\normalsize $^{2}$Hefei National Laboratory, University of Science and Technology of China,\\
\normalsize Hefei 230088, China
}

\date{December 2026}
\makeatother
\begin{document}
\maketitle
\begin{abstract}
Maintaining coherent oscillations in an autonomous system requires a continuous energy input. Does increasing this input necessarily improve temporal coherence? We address this question using the quantum van der Pol oscillator, in which the dissipative processes that sustain oscillations also generate fluctuations. By combining a semiclassical phase reduction with the steady-state energy balance, we obtain an analytical relation between input power and phase diffusion. We find that their relationship depends on how the input power is varied: increasing the gain can increase phase diffusion, even as more power is supplied, whereas varying the nonlinear loss produces a different trend. This dependence arises from the competition between the growth of the oscillation amplitude, which tends to stabilize the phase, and the enhancement of noise, which tends to randomize it.  Beyond the semiclassical regime, the pathway dependence of first-order coherence decay is confirmed by full Liouvillian calculations and explained through adiabatic elimination in the low-excitation limit. Our results show that input power alone does not determine temporal coherence: the physical pathway through which energy is supplied and dissipated also matters.
\end{abstract}

\section{Introduction}

Self-oscillators generate periodic motion without an external
periodic drive and are ubiquitous in physical, chemical, and
biological systems~\cite{Jenkins2013}. Their autonomous rhythms
underpin diverse phenomena and functions, including biological
timing, signal generation, and
synchronization~\cite{Jenkins2013,Winfree2001,Pikovsky2001}.
This periodic motion is sustained by a continuous exchange of
energy with the environment, whereas temporal coherence is limited
by fluctuations that cause the oscillation phase to diffuse,
leading to a loss of phase memory and a broadening of the
oscillation spectrum. A basic question is therefore how the energy
required to maintain an oscillation is related to its temporal
coherence.

Previous studies of biochemical and stochastic oscillators have shown that phase
diffusion can be suppressed by increasing free-energy dissipation,
leading to inverse energy--accuracy
relations~\cite{cao2015free,Cao2020,SantolinFalasco2025,Seifert22universal,yj2t-frgz}. In these systems, additional
energy dissipation supports larger-amplitude oscillations and thereby reduces
the phase uncertainty caused by fluctuations. In quantum
self-oscillators, however, dissipation can play a dual role: it
sustains and stabilizes oscillations, but also generates
fluctuations that degrade their coherence. This dual role raises
the question of whether the energy--accuracy picture established
in biochemical oscillators extends to autonomous quantum
oscillators. The quantum van der Pol (qVdP) oscillator provides a
paradigmatic setting for examining this interplay. It has been
widely used to study self-sustained quantum oscillations,
synchronization, and phase
dynamics~\cite{Lee2013,Walter2014,PhysRevLett.112.094102,
PhysRevA.95.041802,PhysRevLett.119.133601,BenArosh2021}, and its
recent experimental realizations have further established its
physical relevance~\cite{li2025experimental,w1bm-wjl4}.

Here, by adopting a semiclassical phase-reduction approach and
using the Lindblad energy balance to define the steady-state power
supplied through the single-photon gain channel, we obtain an
analytical relation between this input power and the
phase-diffusion coefficient. Although this relation has a shifted
inverse form similar to that reported for biochemical
oscillators~\cite{cao2015free}, our key finding is that phase
diffusion does not necessarily decrease with increasing input
power; instead, the trend depends on which dissipative process is
varied. In particular, increasing the gain at fixed nonlinear loss
can enhance phase diffusion even as more power is supplied,
whereas varying the nonlinear loss at fixed gain reduces phase
diffusion with increasing input power in the parameter ranges
examined. This behavior reflects a competition between amplitude
growth and noise enhancement: a larger oscillation amplitude
reduces the phase disturbance caused by a given fluctuation,
whereas increasing the gain also strengthens the associated noise.
The relation further contains an additive contribution
$\gamma_{2}/2$, reflecting the multiplicative noise associated
with two-photon loss. Beyond the semiclassical regime, full Liouvillian calculations confirm the pathway dependence of first-order coherence decay, while a low-excitation adiabatic analysis traces this dependence to the distinct responses of stationary populations and one-photon coherence to gain and nonlinear loss. \\ \\
The remainder of the paper is organized as follows. Section 2.1 derives the semiclassical phase dynamics and the amplitude-weighted phase-diffusion coefficient. Section 2.2 defines the steady-state input power from the Lindblad energy balance and examines how the energy cost--phase diffusion relation depends on the parameter-variation protocol. Section 2.3 extends the analysis to the deep quantum regime by combining full Liouvillian calculations of first-order coherence with a low-excitation adiabatic interpretation. Section 3 summarizes the main conclusions.

\section{Energetic Cost and Temporal Coherence}
\subsection{Semiclassical phase dynamics and phase diffusion}
\begin{figure}[t]
\centering
\includegraphics[width=\linewidth]{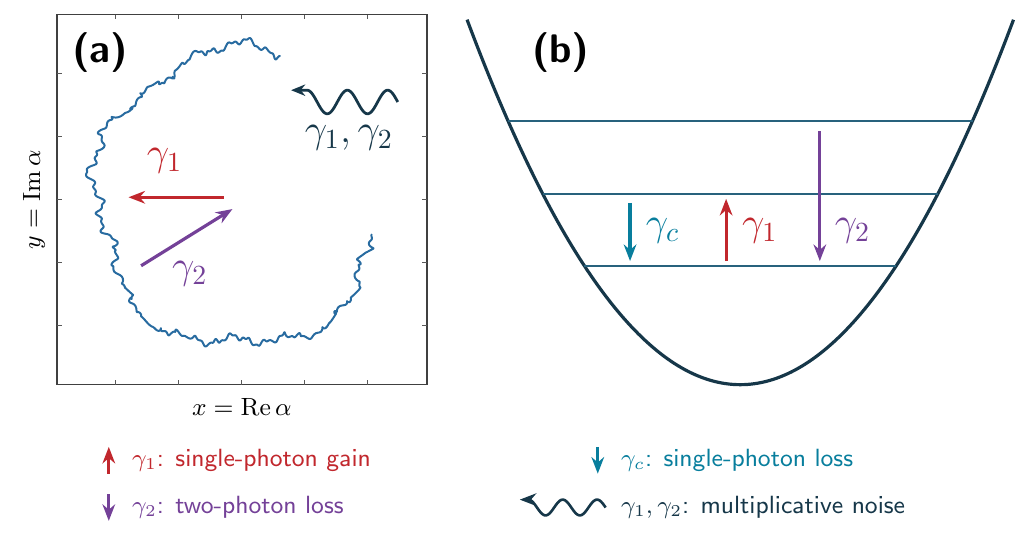}
\caption{Schematic of the quantum van der Pol (qVdP) oscillator. (a) Stochastic trajectory in the $(x,y)$ plane, where $x=\mathrm{Re}(\alpha)$ and $y=\mathrm{Im}(\alpha)$, and $\alpha$ is the complex variable in the $P$ representation of the qVdP oscillator. The single-photon gain rate $\gamma_{1}$ drives linear amplification, while the two-photon loss rate $\gamma_{2}$ provides nonlinear damping. Both rates also determine the strength of the intrinsic multiplicative noise. (b) Energy-level picture of the three dissipative channels: single-photon gain ($\gamma_{1}$), single-photon loss ($\gamma_{c}$), and two-photon loss ($\gamma_{2}$), corresponding to upward one-photon, downward one-photon, and downward two-photon transitions, respectively.}
\label{fig:schematic}
\end{figure}

We consider a single quantum van der Pol (qVdP) oscillator governed by the Lindblad master equation
\begin{equation}
\dot{\rho}=-i[H,\rho]+\gamma_{1}D(a^{\dagger})\rho+\gamma_{c}D(a)\rho+\gamma_{2}D(a^{2})\rho,
\label{eq:lindblad}
\end{equation}
where
\begin{equation}
H=\omega_{0}a^{\dagger}a,\qquad D(L)\rho=L\rho L^{\dagger}-\frac{1}{2}\{L^{\dagger}L,\rho\}.
\label{eq:hamiltonian-dissipator}
\end{equation}
Here, $\gamma_{1}$ is the single-photon gain rate, $\gamma_{c}$ is the linear loss rate, and $\gamma_{2}$ is the two-photon loss rate. The gain and the two loss channels compete to produce the nonlinear dynamics characteristic of the van der Pol oscillator. An intuitive illustration of these three dissipative processes is given in Fig.~\ref{fig:schematic}(b).

Extracting phase information directly from Eq.~\eqref{eq:lindblad} is nontrivial, since the Lindblad description does not single out a well-defined oscillatory phase. To make the phase dynamics explicit, we map the master equation onto a stochastic description using the Glauber--Sudarshan $P$ representation. In this representation, the density matrix is expanded in coherent states\cite{PhysRev.131.2766},
\begin{equation}
   \rho=\int P(\alpha,\alpha^{*})|\alpha\rangle\langle\alpha|\,d^{2}\alpha 
\end{equation}

so that the operators $a$ and $a^{\dagger}$ correspond to the complex variables $\alpha$ and $\alpha^{*}$, respectively. Each Lindblad term in Eq.~\eqref{eq:lindblad} can then be expressed as a differential operator acting on $P(\alpha,\alpha^{*})$. After integration by parts, the master equation takes the form of a Fokker--Planck equation, with drift and diffusion terms determined by the gain and loss channels.

To make the oscillatory structure explicit, we write the complex amplitude as $\alpha=x+iy$, where $x=\mathrm{Re}\,\alpha$ and $y=\mathrm{Im}\,\alpha$. The resulting dynamics are therefore described in the phase space $(x,y)$, as illustrated in Fig.~\ref{fig:schematic}(a). In the regime $\gamma_{2}\ll\gamma_{1}$, the deterministic drift can be reduced to the Landau--Stuart form, with the control parameter 
\begin{equation}
\mu=\frac{\gamma_{1}-\gamma_{c}}{2}
\end{equation}
The sign of $\mu$ distinguishes two dynamical regimes. For $\mu>0$, the system is in the supercritical regime, where the deterministic normal form supports a limit cycle. For $\mu<0$, it is in the subcritical regime, where the deterministic normal form has no limit cycle and oscillations can only be induced by noise~\cite{Ma2008,kato2021quantum,xiao2007effects}. The explicit Fokker--Planck equation and its reduction to the normal form are provided in the Supplementary Material.

We first introduce a linear transformation $(y,x)^{T}=G(u,v)^{T}$ and then transform to amplitude--phase variables through $u+iv=re^{i\theta}$, where $G$ is the linear transformation specified in the Supplementary Material. Applying stochastic averaging~\cite{Ma2008,ROBERTS1986111} to eliminate the residual dependence on the fast phase, we obtain the averaged stochastic equations
\begin{equation}
dr=A_{r}(r)\,dt+\sqrt{B_{r}(r)}\,dW_{r},\qquad d\theta=\Omega\,dt+\frac{1}{r}\sqrt{B_{\theta}(r)}\,dW_{\theta},
\label{eq:averaged-sdes}
\end{equation}
with
\begin{equation}
A_{r}(r)=\mu r+C_{r}r^{3}+\frac{B_{\theta}(r)}{2r},\qquad C_{r}=-\gamma_{2},\qquad \Omega=\sqrt{\omega_{0}^{2}-\frac{\gamma_{2}^{2}}{16}},
\label{eq:radial-coefficients}
\end{equation}
and
\begin{equation}
B_{r}(r)=\frac{\gamma_{1}}{2}-\frac{\gamma_{2}}{2}r^{2},\qquad B_{\theta}(r)=\frac{\gamma_{1}}{2}+\frac{\gamma_{2}}{2}r^{2}.
\label{eq:noise-coefficients}
\end{equation}
Here, $W_{r}$ and $W_{\theta}$ are independent Wiener processes. Equation~\eqref{eq:averaged-sdes} is the central dynamical description: the radial dynamics determine the oscillation amplitude, while the angular dynamics describe phase evolution and its fluctuations. The phase advances at the constant angular frequency $\Omega$, whereas its noise amplitude depends on the instantaneous radius through $B_{\theta}(r)/r^{2}$.

The phase-noise amplitude is singular at $r=0$. Consequently, a direct stationary average of the local phase-diffusion strength, $B_{\theta}(r)/r^{2}$, is divergent. To obtain a well-defined measure of phase diffusion, we therefore adopt the amplitude-weighted definition
\begin{equation}
D_{\theta}\equiv\lim_{t\to\infty}\frac{\mathrm{Var}[r\theta(t)]}{\langle r^{2}\rangle_{\mathrm{ss}}\,t}.
\label{eq:dtheta-definition}
\end{equation}
This definition weights the phase fluctuations by the oscillation amplitude and avoids the singular contribution associated with the origin, where the phase itself is ill-defined. It thus provides a measure of phase randomization that remains meaningful across the semiclassical regimes considered here.

Because the phase-noise amplitude in Eq.~\eqref{eq:averaged-sdes} depends on the fluctuating radial variable, the phase variance cannot in general be characterized by simply evaluating the noise strength at a fixed radius. Following the stochastic normal-form procedure of Ref.~\cite{Ma2008}, we instead average over the stationary distribution of the radial variable, obtained from the radial Fokker--Planck equation associated with
\begin{equation}
dr=A_{r}(r)\,dt+\sqrt{B_{r}(r)}\,dW_{r}.
\label{eq:radial-sde}
\end{equation}
This procedure eliminates the radial fluctuations and yields the amplitude-weighted phase-diffusion coefficient
\begin{equation}
D_{\theta}=\frac{\gamma_{1}}{2\langle r^{2}\rangle_{\mathrm{ss}}}+\frac{\gamma_{2}}{2},
\label{eq:dtheta-result}
\end{equation}
where $\langle r^{2}\rangle_{\mathrm{ss}}$ is the steady-state mean squared radial amplitude.

\subsection{Energetic cost and parameter-dependent phase diffusion}
Having established the phase-diffusion coefficient, we now turn to the energetic cost required to sustain the oscillation. The qVdP oscillator is an autonomous nonequilibrium system: its oscillatory dynamics are maintained by a continuous energy flow from the gain channel to the dissipative channels. The steady-state energy balance therefore provides a natural way to quantify the energetic cost and connect it to the phase diffusion derived above.

Consider the time evolution of the mean energy $\langle H\rangle$:
\begin{equation}
\frac{d}{dt}\langle H\rangle=\gamma_{1}\mathrm{Tr}\!\left[HD(a^{\dagger})\rho\right]+\gamma_{c}\mathrm{Tr}\!\left[HD(a)\rho\right]+\gamma_{2}\mathrm{Tr}\!\left[HD(a^{2})\rho\right].
\label{eq:energy-balance}
\end{equation}
The first term, associated with the single-photon gain $\gamma_{1}D(a^{\dagger})$, injects energy into the oscillator; the second and third terms, associated with the linear loss $\gamma_{c}D(a)$ and the two-photon loss $\gamma_{2}D(a^{2})$, remove it. In the steady state, the mean energy is stationary, so the energy supplied by the gain channel balances the total energy dissipated through the two loss channels. We thus identify the steady-state energetic cost with the input power supplied by the gain channel:
\begin{equation}
\dot{W}=\gamma_{1}\mathrm{Tr}\!\left[HD(a^{\dagger})\rho_{\mathrm{ss}}\right].
\label{eq:power-definition}
\end{equation}
Using $H=\omega_{0}a^{\dagger}a$ and the adjoint action of the gain dissipator, which replaces $H$ by $\omega_{0}(1+a^{\dagger}a)$ inside the trace, we obtain
\begin{equation}
\dot{W}=\gamma_{1}\omega_{0}(1+\langle n\rangle),
\label{eq:power-occupation}
\end{equation}
where $n=a^{\dagger}a$ and $\langle n\rangle=\mathrm{Tr}(n\rho_{\mathrm{ss}})$ is the steady-state mean occupation. This expression shows that the input power is determined by both the gain rate and the mean occupation of the oscillator. Thus, changing the gain rate can modify the energetic cost not only by changing the energy supplied per unit time, but also by changing the steady-state occupation.

To connect the input power to the phase-diffusion coefficient in Eq.~\eqref{eq:dtheta-result}, we need to relate the quantum mean occupation to the radial amplitude introduced in the semiclassical reduction. Within this reduction, the transformed variables are normalized such that
\begin{equation}
\langle n\rangle=\langle u^{2}+v^{2}\rangle=\langle r^{2}\rangle_{\mathrm{ss}}.
\label{eq:occupation-radius}
\end{equation}
This correspondence allows the energetic cost and phase diffusion to be expressed through the same steady-state amplitude, and holds within the semiclassical description used to derive Eq.~\eqref{eq:dtheta-result}.

Eliminating $\langle n\rangle$ between Eqs.~\eqref{eq:power-occupation} and \eqref{eq:dtheta-result}, we arrive at the energy cost--phase diffusion relation
\begin{equation}
D_{\theta}=\frac{\gamma_{1}}{2[\dot{W}/({\gamma_{1}\omega_{0}})-1]}+\frac{\gamma_{2}}{2}.
\label{eq:energy-coherence-relation}
\end{equation}

\begin{figure}[h]
\centering
\includegraphics[width=0.8\linewidth]{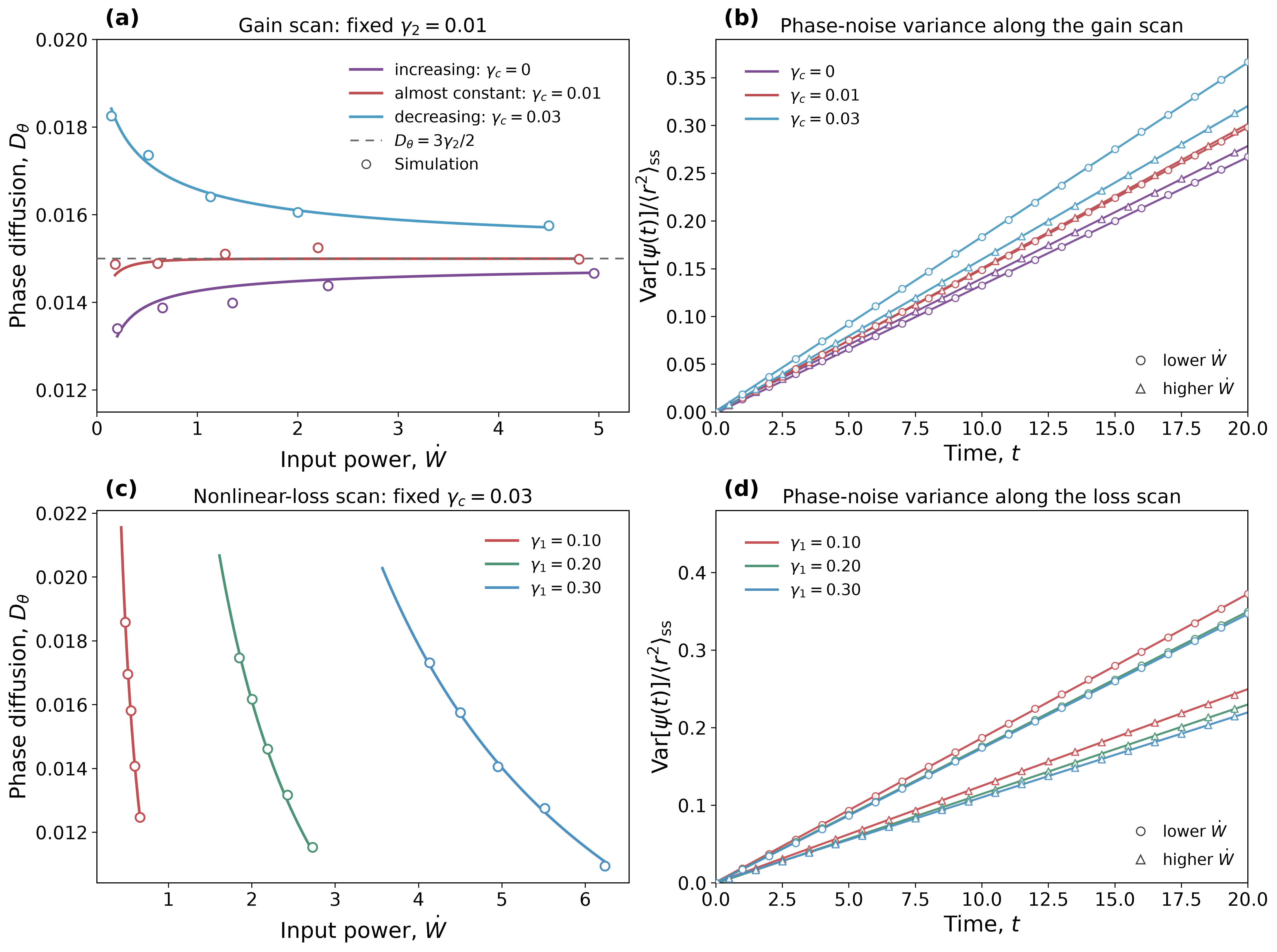}
\caption{Phase diffusion and phase-noise accumulation under two parameter-variation protocols. (a) Phase-diffusion coefficient $D_{\theta}$ as a function of input power $\dot{W}$, with the gain rate $\gamma_{1}$ varied from $0.05$ to $0.30$ at fixed $\gamma_{2}=0.01$ and for the indicated values of $\gamma_{c}$. Solid lines represent theoretical results, and open circles denote stochastic simulation results. (b) Time evolution of the normalized phase-noise variance $\mathrm{Var}[r\theta(t)]/\langle r^{2}\rangle_{\mathrm{ss}}$ for selected parameter pairs from (a). The pairs of $\gamma_{1}$ values are $(0.05,0.10)$, $(0.10,0.15)$, and $(0.05,0.20)$ for $\gamma_{c}=0$, $0.01$, and $0.03$, respectively. Circles and triangles represent the lower- and higher-power cases, respectively. (c) $D_{\theta}$ versus $\dot{W}$ with the nonlinear loss rate $\gamma_{2}$ varied from $0.007$ to $0.013$ at fixed $\gamma_{c}=0.03$ and for $\gamma_{1}=0.10$, $0.20$, and $0.30$. (d) Normalized phase-noise variance for $\gamma_{2}=0.007$ and $0.011$ at each $\gamma_{1}$ value in (c), with circles and triangles again denoting the lower- and higher-power cases, respectively. In (b) and (d), solid lines are linear fits over $4\leq t\leq20$. The stochastic results are obtained from $60{,}000$ trajectories for each parameter set. The oscillator frequency is $\omega_{0}=1$.}
\label{fig:phase-diffusion-protocols}
\end{figure}

This is the central result of the paper. Although Eq.~\eqref{eq:energy-coherence-relation} has a reciprocal dependence on the input power through its amplitude-dependent term, this form alone does not determine how phase diffusion changes when the energetic cost is increased. The key point is that the input power can be varied through different dissipative parameters, and these parameters also affect the oscillator amplitude and its intrinsic noise. We therefore distinguish two protocols: varying the gain rate at fixed nonlinear loss, and varying the nonlinear loss rate at fixed gain. As shown below, these two protocols lead to qualitatively different responses of phase diffusion to the input power.

The first protocol varies the gain rate $\gamma_{1}$ while keeping $\gamma_{2}$ fixed. As shown in Fig.~\ref{fig:phase-diffusion-protocols}(a), the dependence of the phase-diffusion coefficient $D_{\theta}$ on the input power $\dot{W}$ is not universally decreasing. For sufficiently small $\gamma_{c}$, increasing $\gamma_{1}$ can lead to an increase in $D_{\theta}$, or leave it nearly unchanged. By contrast, for larger $\gamma_{c}$, $D_{\theta}$ decreases with increasing $\dot{W}$, as expected from the classical picture. Thus, even though $\dot{W}$ increases monotonically with $\gamma_{1}$, the resulting change in phase diffusion depends on the linear loss rate $\gamma_{c}$.

The time evolution of the normalized phase-noise variance in Fig.~\ref{fig:phase-diffusion-protocols}(b) provides a complementary view of these different responses. For each value of $\gamma_{c}$, we compare two gain rates, with the circles and triangles representing the lower- and higher-power cases, respectively. The slope of $\mathrm{Var}[\psi(t)]/\langle r^{2}\rangle_{\mathrm{ss}}$ measures the growth rate of the normalized phase noise and is therefore directly related to $D_{\theta}$. For $\gamma_{c}=0$, the higher-power case exhibits a steeper growth, consistent with the increase of $D_{\theta}$ in Fig.~\ref{fig:phase-diffusion-protocols}(a). For $\gamma_{c}=0.01$, the two growth rates are close, reflecting the weak dependence of $D_{\theta}$ on input power. For $\gamma_{c}=0.03$, the higher-power case has a smaller growth rate, consistent with the conventional decreasing trend. These time-domain results confirm that the distinct trends in Fig.~\ref{fig:phase-diffusion-protocols}(a) correspond to genuine differences in phase-noise accumulation, rather than merely to the way the data are represented as a function of input power.

The second protocol varies the nonlinear loss rate $\gamma_{2}$ while keeping $\gamma_{1}$ fixed. In this case, $D_{\theta}$ decreases monotonically with increasing input power, as shown in Fig.~\ref{fig:phase-diffusion-protocols}(c). This behavior is consistent with the classical expectation that a larger input power is associated with weaker phase diffusion. Figure~\ref{fig:phase-diffusion-protocols}(d) further illustrates this trend through the time evolution of the normalized phase-noise variance. For each of the three values of $\gamma_{1}$, the higher-power case exhibits a smaller slope than the lower-power case. The reduction in the growth rate is consistent with the decrease of $D_{\theta}$ in Fig.~\ref{fig:phase-diffusion-protocols}(c), showing that the same qualitative response is obtained from both the phase-diffusion coefficient and the direct time-domain measure of phase-noise accumulation. Taken together, Figs.~\ref{fig:phase-diffusion-protocols}(a)--(d) demonstrate that the energy--coherence relation depends on the parameter pathway: increasing the input power by changing $\gamma_{1}$ can either enhance or suppress phase diffusion, whereas increasing it by changing $\gamma_{2}$ suppresses phase diffusion throughout the parameter range considered here.

The offset $\gamma_{2}/2$ in Eq.~\eqref{eq:energy-coherence-relation} is not a technical artifact of the semiclassical reduction. It originates from the anisotropic part of the diffusion matrix in the $P$-representation Fokker--Planck equation, generated by the two-photon loss channel. This contribution has no analogue in a classical van der Pol oscillator subject to externally added isotropic white noise, for which only the amplitude-dependent term survives. The offset therefore reflects a structural difference between quantum gain/loss fluctuations and classical noise: the same two-photon process that stabilizes the oscillation amplitude also contributes directly to phase noise. Nonlinear saturation and quantum phase fluctuations are thus intrinsically coupled in the qVdP oscillator.

The offset alone, however, does not determine the asymptotic value of the phase-diffusion coefficient. At fixed $\gamma_{2}$, the amplitude-dependent term in $D_{\theta}$ approaches $\gamma_{2}$ as $\gamma_{1}\to\infty$. The two contributions then give $D_{\theta}\to3\gamma_{2}/2$ in the semiclassical limit. This asymptotic behavior is consistent with the nearly horizontal curve in Fig.~\ref{fig:phase-diffusion-protocols}(a), which approaches the value $D_{\theta}=3\gamma_{2}/2$ (gray dashed line) as the input power increases.

\begin{figure}[htbp]
\centering
\includegraphics[width=0.9\linewidth]{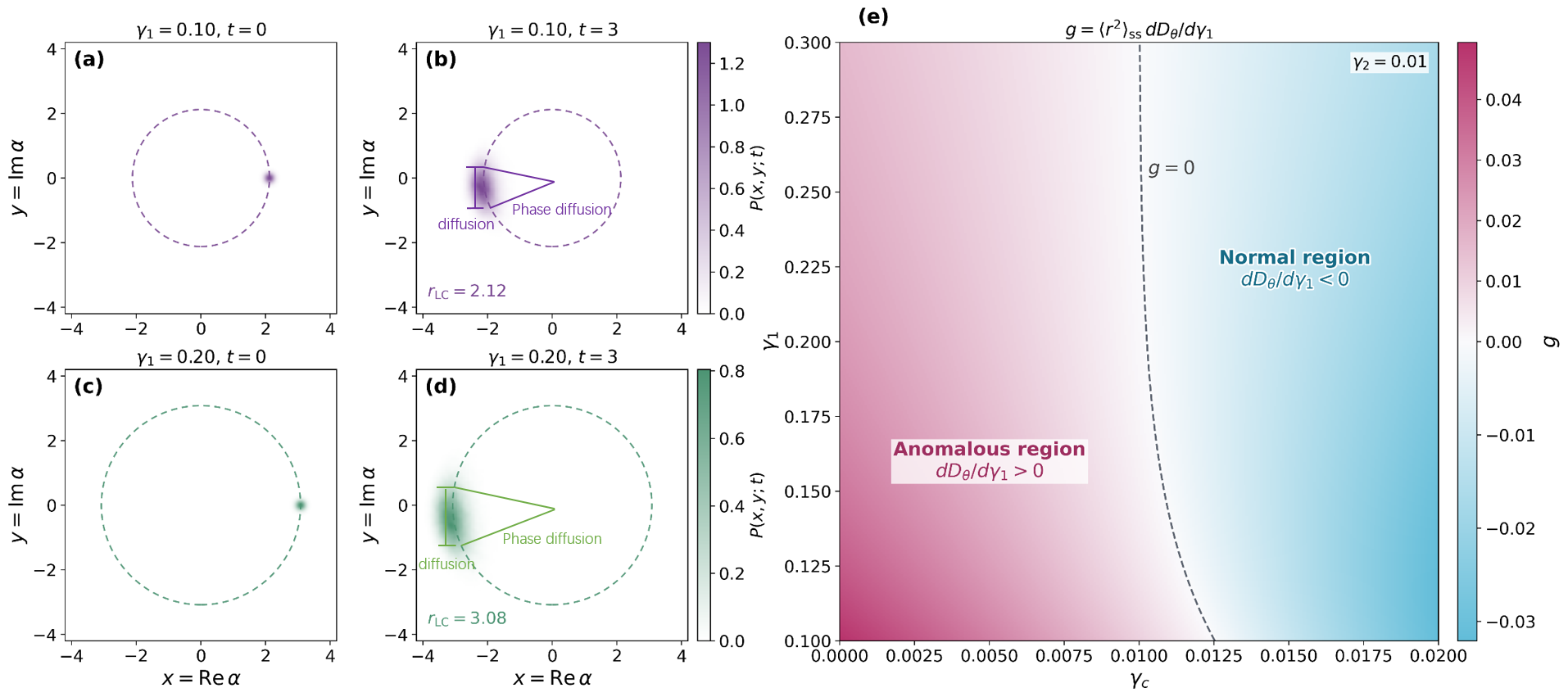}
\caption{Transient phase-space distributions and gain sensitivity of the phase-diffusion coefficient. (a--d) Phase-space distributions $P(x,y;t)$ in the $P$ representation, where $x=\mathrm{Re}\,\alpha$ and $y=\mathrm{Im}\,\alpha$. Panels (a,b) correspond to $\gamma_{1}=0.10$, and panels (c,d) to $\gamma_{1}=0.20$, with $\gamma_{c}=\gamma_{2}=0.01$. The distributions are shown at (a,c) $t=0$ and (b,d) $t=3$. Each initial state is localized on its corresponding deterministic limit cycle at $(x_{0},y_{0})=(r_{\mathrm{LC}},0)$, where $r_{\mathrm{LC}}=\sqrt{(\gamma_{1}-\gamma_{c})/(2\gamma_{2})}$. Dashed circles indicate the deterministic limit cycles. The transient distributions are estimated from $50{,}000$ stochastic trajectories; the color scales in (b) and (d) are independent. (e) Gain sensitivity $g=2\langle r^2\rangle_{ss}dD_\theta/d\gamma_1=1-\partial\ln\langle r^{2}\rangle_{\mathrm{ss}}/\partial\ln\gamma_{1}$ in the $(\gamma_{c},\gamma_{1})$ parameter plane at $\gamma_{2}=0.01$. The dashed curve marks $g=0$, separating the anomalous region, where $dD_{\theta}/d\gamma_{1}>0$, from the normal region, where $dD_{\theta}/d\gamma_{1}<0$. Points A and B correspond to $(\gamma_{c},\gamma_{1})=(0.01,0.10)$ and $(0.01,0.20)$, respectively.}
\label{fig:phase-space-sensitivity}
\end{figure}

We next provide an intuitive interpretation of the anomalous response observed when $\gamma_{1}$ is varied. In Fig.~\ref{fig:phase-space-sensitivity}(a)--(d), the system is initially localized at a point on its deterministic limit cycle, and the subsequent evolution of the phase-space distribution is followed. As time proceeds, quantum noise causes the initially localized distribution to spread around its evolving phase-space position. The extent of this spreading is controlled by the noise strength, while the nonlinear dynamics determines the radius of the limit cycle, and hence the distance of the distribution from the origin. From the viewpoint of the origin, phase diffusion can therefore be understood as the angular spreading of this distribution. It depends jointly on the noise-induced spreading and the limit-cycle radius.

Changing $\gamma_{1}$ affects both ingredients: it changes the noise strength and modifies the nonlinear dynamics that sets the limit-cycle radius. The resulting phase diffusion is determined by the competition between these effects. Since the input power $\dot{W}$ increases monotonically with $\gamma_{1}$, this competition explains why increasing the input power can either increase or decrease $D_{\theta}$, or produce only a weak change, depending on the other system parameters. This interpretation is quantified by the gain sensitivity shown in Fig.~\ref{fig:phase-space-sensitivity}(e), which shows $g=2\langle r^2\rangle_{ss}dD_\theta/d\gamma_1=1-\frac{\partial\ln\langle r^{2}\rangle_{\mathrm{ss}}}{\partial\ln\gamma_{1}}$. 
At fixed $\gamma_{2}$, the sign of $g$ determines the sign of the response of $D_{\theta}$ to $\gamma_{1}$: $g>0$ corresponds to $dD_{\theta}/d\gamma_{1}>0$, whereas $g<0$ corresponds to $dD_{\theta}/d\gamma_{1}<0$. The dashed curve $g=0$ in Fig.~\ref{fig:phase-space-sensitivity}(e) therefore separates the anomalous region, where increasing the input power increases phase diffusion, from the normal region, where it decreases phase diffusion. This parameter-space structure makes explicit how the competition between noise strength and oscillation amplitude underlies the different responses observed in Fig.~\ref{fig:phase-diffusion-protocols}(a).

\subsection{Deep-quantum coherence}
The energy cost--phase diffusion relation in Eq.~\eqref{eq:energy-coherence-relation} is derived within the semiclassical normal-form framework, which relies on a well-defined oscillatory amplitude and a meaningful amplitude--phase description. In the deep quantum regime, however, quantum fluctuations become sufficiently strong that the oscillator is no longer well described as a noisy limit-cycle system. In particular, the phase-diffusion coefficient derived above is no longer an appropriate measure of temporal coherence. To extend our investigation beyond the semiclassical regime, we turn to the first-order coherence function
\begin{equation}
G^{(1)}(\tau)=\langle a^{\dagger}(\tau)a(0)\rangle,
\end{equation}
which directly characterizes the persistence of phase coherence in the quantum dynamics. We quantify temporal coherence by its asymptotic decay rate $\Gamma_{G^{(1)}}$, defined through
\begin{equation}
    |G^{(1)}(\tau)|\sim e^{-\Gamma_{G^{(1)}}\tau}\qquad (\tau\to\infty)
\end{equation}

This measure is also connected to the phase-diffusion description in the semiclassical regime. When amplitude fluctuations around the limit cycle are small, writing $\alpha=re^{i\theta}$ gives
\begin{equation}
G^{(1)}(\tau)\simeq\langle r^{2}\rangle_{\mathrm{ss}}\left\langle e^{-i[\theta(\tau)-\theta(0)]}\right\rangle.
\end{equation}
Thus, the decay of $|G^{(1)}(\tau)|$ reflects the loss of phase memory. Under the Gaussian phase-diffusion approximation, when the phase variance grows as $D_{\theta}\tau$, the corresponding decay rate is $\Gamma_{G^{(1)}}\simeq D_{\theta}/2$. This relation provides a connection between the first-order coherence function and the phase-diffusion coefficient in the semiclassical regime. Importantly, in the deep quantum regime considered below, we evaluate $\Gamma_{G^{(1)}}$ directly from the quantum dynamics, without relying on this semiclassical approximation.

To understand how this pathway dependence arises without invoking a semiclassical phase, we consider the large-$\gamma_{2}$ limit. The strong two-photon loss makes the populations of levels with $n\geq3$ negligible, while $|2\rangle$ remains a weakly populated intermediate state. Retaining $|0\rangle$, $|1\rangle$, and $|2\rangle$, and adiabatically eliminating the weakly populated second excited level, yields the approximate coherence decay rate
\[
\Gamma_{G^{(1)}}^{\mathrm{(ad)}}
\simeq
\frac{3\gamma_{1}+\gamma_{c}}{2}
-\frac{2\gamma_{1}\gamma_{c}}
{\gamma_{2}+\gamma_{1}+\frac{3}{2}\gamma_{c}}.
\]
To leading order in $1/\gamma_{2}$, the corresponding input power is
\[
\dot{W}\simeq
\gamma_{1}\omega_{0}
\left[
1+\frac{\gamma_{1}}{\gamma_{c}+3\gamma_{1}}
+\frac{\gamma_{1}^{2}(4\gamma_{c}+5\gamma_{1})}
{\gamma_{2}(\gamma_{c}+3\gamma_{1})^{2}}
\right]
+O(\gamma_{2}^{-2}).
\]
These expressions make the pathway dependence explicit. At fixed $\gamma_{2}$ and $\gamma_{c}$, increasing $\gamma_{1}$ raises both the input power and the coherence decay rate in this regime. At fixed $\gamma_{1}$ and $\gamma_{c}$, increasing $\gamma_{2}$ also increases $\Gamma_{G^{(1)}}$, but lowers $\dot{W}$. Consequently, the decay rate increases with input power along the gain-variation path, whereas it decreases with increasing input power along the nonlinear-loss path, corresponding to reducing $\gamma_{2}$. The approximate analysis thus distinguishes two responses that do not depend on a semiclassical phase variable: the input power is determined by the stationary populations, whereas $\Gamma_{G^{(1)}}$ measures the decay of one-photon coherence between adjacent Fock states.

\begin{figure}[t]
\centering
\includegraphics[width=\linewidth]{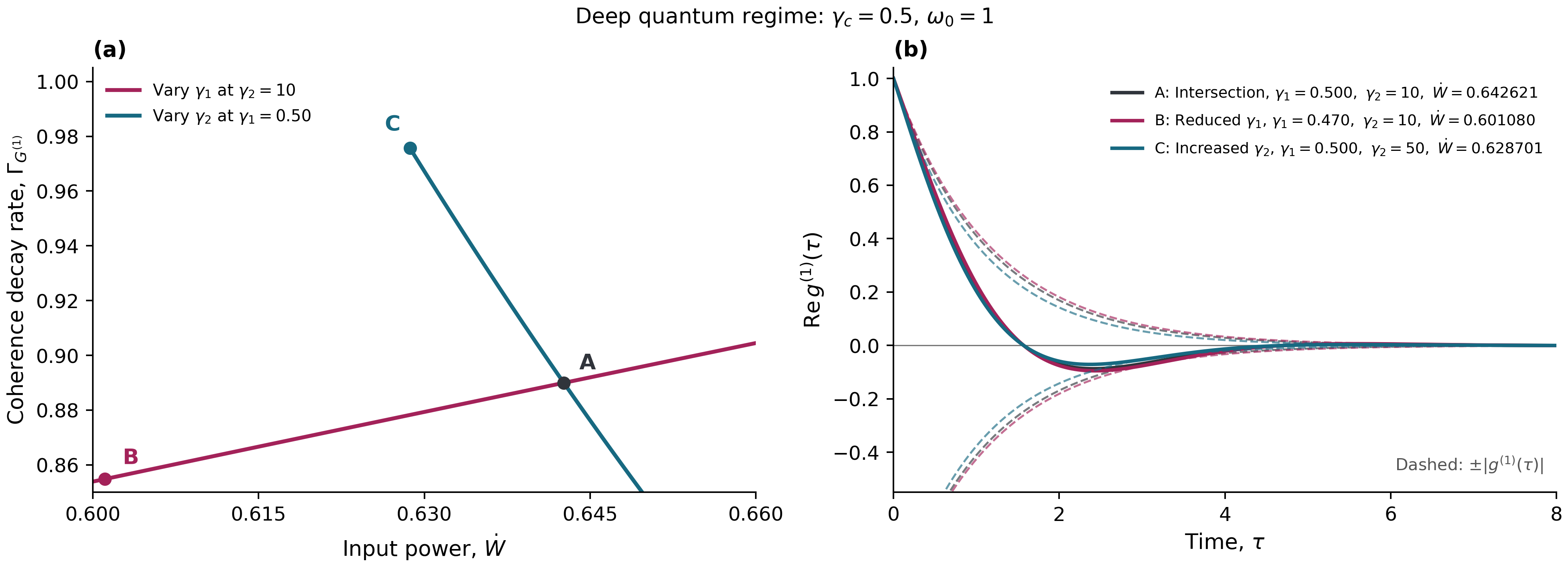}
\caption{Pathway-dependent coherence decay in the deep quantum regime. (a) Asymptotic decay rate $\Gamma_{G^{(1)}}$ versus input power along the gain-variation path at $\gamma_{2}=10$ and the nonlinear-loss path at $\gamma_{1}=0.50$. Point A, $(\gamma_{1},\gamma_{2})=(0.50,10)$, is common to both paths; point B, $(0.47,10)$, reduces the gain; and point C, $(0.50,50)$, increases the nonlinear loss. (b) Normalized first-order coherence $g^{(1)}(\tau)=G^{(1)}(\tau)/G^{(1)}(0)$ for A, B, and C. Solid curves show $\operatorname{Re}g^{(1)}(\tau)$, and dashed curves show the envelopes $\pm|g^{(1)}(\tau)|$. The full Lindblad dynamics is used for both panels; the asymptotic rates in (a) are obtained from the leading eigenvalue in the first-order coherence sector, and the input power is calculated from the corresponding steady state. Throughout, $\gamma_{c}=0.5$ and $\omega_{0}=1$.}
\label{fig:deep-quantum-coherence}
\end{figure}

The full Liouvillian calculations in Fig.~\ref{fig:deep-quantum-coherence} confirm these trends beyond the low-excitation approximation. Starting from the reference point A, reducing $\gamma_{1}$ to reach B lowers the input power and simultaneously reduces $\Gamma_{G^{(1)}}$. By contrast, increasing $\gamma_{2}$ to reach C slightly lowers the input power but increases the decay rate. Panel (b) makes these differences visible in the time domain: the coherence envelope decays fastest for C, slowest for B, and at an intermediate rate for A. The numerical results therefore provide a direct dynamical illustration of the opposite energy--coherence responses predicted by the approximate expressions.

The energetic cost alone therefore does not uniquely determine the temporal coherence; the response depends on which dissipative channel is varied. These results demonstrate that the parameter-path dependence identified through the semiclassical phase-diffusion analysis persists in the deep quantum regime, even though the underlying coherence measure is now obtained directly from the quantum dynamics. Increasing the energetic input can either accelerate or slow down the decay of temporal coherence, depending on the control parameter.

\section{Conclusion}
In this work, we have investigated the relation between energetic cost and phase diffusion in a single quantum van der Pol oscillator. By recasting the Lindblad dynamics into amplitude--phase variables and applying stochastic normal-form theory near the Hopf bifurcation, we obtained an analytical expression for the amplitude-weighted phase-diffusion coefficient $D_{\theta}$ on both sides of the Hopf threshold within the semiclassical regime. Combining this expression with the steady-state input power defined from the Lindblad energy balance yields a shifted reciprocal relation between energetic cost and phase diffusion.

Despite its reciprocal form, this relation does not imply that phase diffusion necessarily decreases with increasing input power. At fixed nonlinear loss, varying the gain rate can either increase or decrease $D_{\theta}$, whereas varying the nonlinear loss at fixed gain yields a monotonic decrease of $D_{\theta}$ with input power. This dependence on how the parameters are varied arises because the dissipative channels jointly determine the nonlinear dynamics and the noise strength, whose competing effects govern phase diffusion. Energetic cost alone therefore does not determine the phase stability of the oscillator.

A distinct quantum contribution to this relation is the additive offset $\gamma_{2}/2$, arising from multiplicative noise associated with two-photon loss. This contribution is absent in a classical limit-cycle model with externally added isotropic white noise and directly links nonlinear amplitude stabilization to phase diffusion. At fixed $\gamma_{2}$, the amplitude-dependent term also remains finite as the gain increases, so that the two contributions together yield $D_{\theta}\to3\gamma_{2}/2$ in the large-gain limit.

We note that alternative phase definitions for the qVdP oscillator have been proposed based on the asymptotic phase of the deterministic limit cycle~\cite{Kato2019}, the Koopman operator~\cite{kato2022definition}, and Lie-algebraic reduction~\cite{Hasegawa24lie}. These definitions each provide a consistent phase variable in the regime where a clear limit cycle exists, but they do not yield closed-form phase dynamics that extend analytically to the subcritical noise-induced regime. The normal-form phase variable adopted here covers both sides of the Hopf threshold within a single expression, which is what allows the energy--coherence relation to be established across the full semiclassical regime.

Beyond the validity of the semiclassical phase reduction, numerical calculations and low-excitation adiabatic analysis reveal a similar dependence on the choice of control parameter in the deep quantum regime. The long-time decay rate of the first-order coherence function increases with input power when the gain is varied at fixed nonlinear loss, but decreases when the nonlinear loss is varied at fixed gain. Although the first-order coherence decay in this regime cannot be described by the semiclassical phase-diffusion coefficient, the contrasting responses to these two parameter variations point to the same underlying feature: the relation between energetic cost and temporal coherence is not uniquely determined by the input power, but depends on the dissipative pathway through which energy is supplied.

More broadly, our results highlight an important aspect of the energy-cost--coherence problem in autonomous quantum systems. While energetic cost is often considered a key factor in assessing the coherence of nonequilibrium dynamics, our findings show that its implications cannot be understood independently of the mechanisms governing energy input and dissipation. Different dissipative pathways can lead to qualitatively different coherence responses, even when the change in input power is considered in the same way. This pathway dependence adds an important dimension to the understanding of energetic cost and temporal coherence in quantum self-oscillators, and suggests that a complete characterization of their tradeoff must account for both the amount of energy supplied and the physical mechanism by which it is supplied.

\bibliographystyle{unsrt}
\bibliography{references}

\section*{Acknowledgments}
This work is supported by NSFC (22533005),Innovation Program for Quantum
Science and Technology (2021ZD0303306). We also thank the support of the robotic AI-Scientist platform of Chinese Academy of Sciences.

\clearpage
\begin{center}
{\Large\bfseries Supplemental Material\par}
\end{center}
\vspace{1em}

\setcounter{section}{0}
\setcounter{subsection}{0}
\setcounter{equation}{0}
\setcounter{table}{0}
\setcounter{figure}{0}
\renewcommand{\thesection}{S\arabic{section}}
\renewcommand{\thesubsection}{S\arabic{section}.\arabic{subsection}}
\renewcommand{\theequation}{S\arabic{equation}}
\renewcommand{\thetable}{S\arabic{table}}
\renewcommand{\thefigure}{S\arabic{figure}}

\section{Derivation of the radial and angular SDEs (Eq.~(5) in the main text)}

\subsection{From the Lindblad equation to the Fokker--Planck equation}

We start from the Lindblad master equation
\begin{equation}
    \dot{\rho}=-i[H,\rho]
    +\gamma_1\mathcal D(a^\dagger)\rho
    +\gamma_c\mathcal D(a)\rho
    +\gamma_2\mathcal D(a^2)\rho,
    \label{eq:sm-lindblad}
\end{equation}
where
\begin{equation}
    H=\omega_0a^\dagger a,
    \qquad
    \mathcal D(L)\rho=L\rho L^\dagger-\frac12\{L^\dagger L,\rho\}.
\end{equation}
Using the Glauber--Sudarshan $P$ representation and writing
$\alpha=x+iy$, the master equation is mapped to a Fokker--Planck
equation (FPE)~\cite{Carmichael1999}
\begin{equation}
    \partial_tP=-\sum_i\partial_i(A_iP)
    +\frac12\sum_{i,j}\partial_i\partial_j(D_{ij}P),
    \qquad i,j\in\{x,y\}.
    \label{eq:sm-fpe}
\end{equation}
To first order in $\gamma_2$, the drift coefficients are
\begin{align}
    A_x&=\frac{\gamma_1-\gamma_c}{2}x+\omega_0y
          -\gamma_2(x^2+y^2)x,\\
    A_y&=-\omega_0x+\frac{\gamma_1-\gamma_c}{2}y
          -\gamma_2(x^2+y^2)y.
    \label{eq:sm-Axy}
\end{align}
In the ordering $(y,x)$ used below, the diffusion matrix is
\begin{equation}
    D=\begin{pmatrix}D_{yy}&D_{yx}\\D_{xy}&D_{xx}\end{pmatrix},
    \label{eq:sm-D}
\end{equation}
with
\begin{align}
    D_{yy}&=\frac{\gamma_1}{2}
             +\frac{\gamma_2}{2}(x^2-y^2),\\
    D_{xx}&=\frac{\gamma_1}{2}
             -\frac{\gamma_2}{2}(x^2-y^2),\\
    D_{xy}&=D_{yx}=-\gamma_2xy.
    \label{eq:sm-D-components}
\end{align}
The same Lindblad channels therefore determine both the nonlinear
drift and the state-dependent noise.

\subsection{Equivalent Stratonovich SDE}

To apply the stochastic-averaging construction of
Ref.~\cite{Ma2008}, we first write the FPE as an equivalent
Stratonovich equation
\begin{equation}
    d\bm z=\bm F\,dt+\bm\sigma\circ d\bm W,
    \qquad
    \bm z=\begin{pmatrix}y\\x\end{pmatrix},
    \qquad
    d\bm W=\begin{pmatrix}dW_1\\dW_2\end{pmatrix},
    \label{eq:sm-stratonovich}
\end{equation}
where $W_1,W_2$ are independent Wiener processes.  We fix the noise
factor as the lower-triangular Cholesky factor of $D$:
\begin{equation}
    \bm\sigma=
    \begin{pmatrix}
        \sqrt{D_{yy}}&0\\
        D_{yx}/\sqrt{D_{yy}}&
        \sqrt{D_{xx}-D_{yx}^2/D_{yy}}
    \end{pmatrix},
    \qquad \bm\sigma\bm\sigma^{\mathsf T}=D.
    \label{eq:sm-sigma}
\end{equation}
Fixing this factor matters because a state-dependent change of the
noise factor also changes the Stratonovich drift.  The It\^o drift
$\bm A$ and the Stratonovich drift $\bm F$ are related by
\begin{equation}
    F_i=A_i-C_i,
    \qquad
    C_i=\frac12\sum_{j,k}\sigma_{jk}\partial_{z_j}\sigma_{ik}.
    \label{eq:sm-cart-correction}
\end{equation}
To first order in $\gamma_2$, the correction reduces to
\begin{equation}
    C_y=\frac14\partial_yD_{yy}=-\frac{\gamma_2}{4}y,
    \qquad
    C_x=\frac12\partial_yD_{yx}+\frac14\partial_xD_{xx}
        =-\frac{3\gamma_2}{4}x.
    \label{eq:sm-Cxy}
\end{equation}
Consequently,
\begin{align}
    dy&=\left[\left(\frac{\gamma_1-\gamma_c}{2}
          +\frac{\gamma_2}{4}\right)y-\omega_0x
          -\gamma_2(x^2+y^2)y\right]dt
          +\sqrt{D_{yy}}\circ dW_1,\\
    dx&=\left[\omega_0y+
          \left(\frac{\gamma_1-\gamma_c}{2}
          +\frac{3\gamma_2}{4}\right)x
          -\gamma_2(x^2+y^2)x\right]dt
          \notag\\
      &\qquad+\frac{D_{yx}}{\sqrt{D_{yy}}}\circ dW_1
          +\sqrt{D_{xx}-D_{yx}^2/D_{yy}}\circ dW_2.
    \label{eq:sm-dy-dx}
\end{align}

\subsection{Normal-form transformation}

The linear drift is not yet in canonical Hopf form because of the
off-diagonal coupling.  We therefore introduce
$\bm z=G\bm q$, with $\bm q=(u,v)^{\mathsf T}$ and
\begin{equation}
    G=\begin{pmatrix}1&0\\c&d\end{pmatrix},
    \qquad
    c=-\frac{\gamma_2}{4\omega_0},
    \qquad
    d=\frac{\Omega}{\omega_0},
    \qquad
    \Omega=\sqrt{\omega_0^2-\frac{\gamma_2^2}{16}}.
    \label{eq:sm-G}
\end{equation}
Thus $y=u$ and $x=cu+dv$.  Defining
$\alpha_0=(\gamma_1-\gamma_c)/2$ and
$\alpha_{\rm S}=\alpha_0+\gamma_2/2$, the linear Stratonovich drift
satisfies
\begin{equation}
    L_{\rm S}=
    \begin{pmatrix}
        \alpha_0+\gamma_2/4&-\omega_0\\
        \omega_0&\alpha_0+3\gamma_2/4
    \end{pmatrix},
    \qquad
    G^{-1}L_{\rm S}G=
    \begin{pmatrix}
        \alpha_{\rm S}&-\Omega\\
        \Omega&\alpha_{\rm S}
    \end{pmatrix}.
    \label{eq:sm-linear-S}
\end{equation}
The shift between $\alpha_{\rm S}$ and $\alpha_0$ is a
noise-factor-dependent Stratonovich correction; the deterministic
threshold of the original It\^o drift remains $\gamma_1=\gamma_c$.

The transformed SDE is
\begin{equation}
    d\bm q=G^{-1}\bm F\,dt
    +G^{-1}\bm\sigma(G\bm q)\circ d\bm W.
    \label{eq:sm-dq}
\end{equation}
Writing the transformed noise factor as
$\bm\Sigma=G^{-1}\bm\sigma(G\bm q)$ gives
\begin{equation}
    \bm\Sigma=
    \begin{pmatrix}
        \sqrt{D_{yy}}&0\\[4pt]
        \dfrac{-c\sqrt{D_{yy}}+D_{yx}/\sqrt{D_{yy}}}{d}&
        \dfrac1d\sqrt{D_{xx}-D_{yx}^2/D_{yy}}
    \end{pmatrix},
    \label{eq:sm-Sigma}
\end{equation}
where $D_{yy},D_{yx},D_{xx}$ are evaluated at
$(y,x)=(u,cu+dv)$.

\subsection{Polar coordinates and explicit noise coefficients}

Writing $u=r\cos\theta$ and $v=r\sin\theta$, ordinary Stratonovich
calculus gives
\begin{align}
    dr&=\cos\theta\,du+\sin\theta\,dv,\\
    d\theta&=\frac1r(-\sin\theta\,du+\cos\theta\,dv).
    \label{eq:sm-polar}
\end{align}
For explicit evaluation, define the three nonzero entries of
$\bm\Sigma$ as
\begin{align}
    P(r,\theta)&=\Sigma_{u1}=\sqrt{D_{yy}},\\
    Q(r,\theta)&=\Sigma_{v1}
    =\frac{-c\sqrt{D_{yy}}+D_{yx}/\sqrt{D_{yy}}}{d},\\
    W(r,\theta)&=\Sigma_{v2}
    =\frac1d\sqrt{D_{xx}-D_{yx}^2/D_{yy}}.
    \label{eq:sm-PQW}
\end{align}
Here $W$ denotes a noise coefficient, not to be confused with the
Wiener processes $W_1,W_2$.  In these coordinates,
\begin{equation}
    dr=f_r\,dt+P\circ dW_1,
    \qquad
    d\theta=f_\theta\,dt+\frac{Q}{r}\circ dW_1
                          +\frac{W}{r}\circ dW_2,
    \label{eq:sm-polar-sde}
\end{equation}
where, to first order in $\gamma_2$,
$f_r=\alpha_{\rm S}r-\gamma_2r^3$ and
$f_\theta=\Omega$.

\subsection{Stochastic averaging and the averaged It\^o equations}

We apply the Stratonovich--Khasminskii stochastic-averaging
construction in the Appendix of Ref.~\cite{Ma2008}.  The slow radial
and phase variables are held fixed inside the noise-correlation
integrals.  For white noise, the resulting averaged equations are
directly in It\^o form: the effective drift contains the derivative
response of the noise factor, and the covariance is the angular
average of the instantaneous covariance.  No second
Stratonovich-to-It\^o conversion is applied to the averaged process.

It is sufficient to evaluate
$\Lambda=\Sigma\Sigma^{\mathsf T}=G^{-1}DG^{-\mathsf T}$.
To first order in $\gamma_2$,
\begin{equation}
    \Lambda=
    \begin{pmatrix}
        \dfrac{\gamma_1}{2}+\dfrac{\gamma_2}{2}(v^2-u^2)&
        \dfrac{\gamma_1\gamma_2}{8\omega_0}-\gamma_2uv\\[6pt]
        \dfrac{\gamma_1\gamma_2}{8\omega_0}-\gamma_2uv&
        \dfrac{\gamma_1}{2}-\dfrac{\gamma_2}{2}(v^2-u^2)
    \end{pmatrix}.
    \label{eq:sm-Lambda-expanded}
\end{equation}
Let $\bm e_r=(\cos\theta,\sin\theta)^{\mathsf T}$ and
$\bm e_t=(-\sin\theta,\cos\theta)^{\mathsf T}$.  Angular averaging
gives the radial and tangential noise intensities
\begin{align}
    B_r(r)&=\overline{\bm e_r^{\mathsf T}\Lambda\bm e_r}
    =\frac{\gamma_1}{2}-\frac{\gamma_2}{2}r^2,\\
    B_\theta(r)&=\overline{\bm e_t^{\mathsf T}\Lambda\bm e_t}
    =\frac{\gamma_1}{2}+\frac{\gamma_2}{2}r^2,
    \label{eq:sm-B-components}
\end{align}
where $\overline{\,\cdot\,}=(2\pi)^{-1}\int_0^{2\pi}(\cdot)\,d\theta$.
The averaged radial--angular covariance vanishes.

The derivative response of the noise factor gives
\begin{equation}
    \overline{\bm e_r^{\mathsf T}G^{-1}\bm C}
    =-\frac{\gamma_2}{2}r,
\end{equation}
while the corresponding angular average vanishes.  The averaged It\^o
radial drift is therefore
\begin{align}
    A_r(r)
    &=\alpha_{\rm S}r-\gamma_2r^3
      -\frac{\gamma_2}{2}r+\frac{B_\theta(r)}{2r}\notag\\
    &=\mu r-\gamma_2r^3+\frac{B_\theta(r)}{2r},
    \qquad \mu=\frac{\gamma_1-\gamma_c}{2}.
    \label{eq:sm-Ar}
\end{align}
The $\gamma_2/2$ shift in $\alpha_{\rm S}$ is thus accounted for and
must not be inserted a second time.  The final averaged equations are
\begin{align}
    dr&=A_r(r)\,dt+\sqrt{B_r(r)}\,dW_r,\\
    d\theta&=\Omega\,dt+\sqrt{\frac{B_\theta(r)}{r^2}}\,dW_\theta,
    \label{eq:sm-dtheta-ito}
\end{align}
with independent Wiener processes $W_r,W_\theta$.  These are Eq.~(5)
of the main text.  The reduction assumes weak normal-form corrections
over one rotation and sufficiently slow radial relaxation.  It also
uses the real-diffusion region $B_r(r)>0$; its stationary-density
construction below is therefore an approximation within the averaged
model, not a replacement for the full quantum steady state.

\section{Stationary radial distribution and its second moment}
\label{sec:sm-radial-moments}

\subsection{Stationary zero-current distribution of $r$}

We work directly with the radial It\^o equation
\begin{equation}
    dr=A_r(r)\,dt+\sqrt{B_r(r)}\,dW_r,
    \label{eq:sm-radial-ito}
\end{equation}
where
\begin{equation}
    A_r(r)=\mu r-\gamma_2r^3+\frac{\gamma_1+\gamma_2r^2}{4r},
    \qquad
    B_r(r)=\frac{\gamma_1-\gamma_2r^2}{2}.
    \label{eq:sm-radial-coefficients}
\end{equation}
For $\gamma_1,\gamma_2>0$, define $R=\gamma_1/\gamma_2$.  The
positive-diffusion interval is $0<r<\sqrt R$.  The stationary radial
FPE is
\begin{equation}
    0=-\partial_r(A_rp_r)+\frac12\partial_r^2(B_rp_r).
    \label{eq:sm-radial-fpe}
\end{equation}
Using the zero-current condition
$2A_rp_r=\partial_r(B_rp_r)$ gives
\begin{equation}
    p_r(r)=\frac{C}{B_r(r)}
    \exp\left[\int^r\frac{2A_r(\rho)}{B_r(\rho)}\,d\rho\right].
    \label{eq:sm-radial-zero-current}
\end{equation}
Evaluating the elementary integral yields the stationary density
\begin{equation}
    \boxed{
    p_r(r)=Z^{-1}r e^{2r^2}(R-r^2)^m,
    \qquad 0<r<\sqrt R,
    }
    \label{eq:sm-pr-exact}
\end{equation}
with
\begin{equation}
    R=\frac{\gamma_1}{\gamma_2},
    \qquad
    m=\frac{\gamma_1+\gamma_c}{\gamma_2}-2.
    \label{eq:sm-m-R}
\end{equation}
The normalization is
\begin{equation}
    Z=\int_0^{\sqrt R}r e^{2r^2}(R-r^2)^m\,dr.
    \label{eq:sm-radial-Z}
\end{equation}
Integrability at the upper edge requires $m>-1$, equivalently
$\gamma_1+\gamma_c>\gamma_2$.  If this condition fails, the
positive compact-support density is not normalizable and cannot be
used as a substitute for the full quantum stationary state.

The second moment follows directly from this radial distribution:
\begin{equation}
    \boxed{
    N\equiv\langle r^2\rangle_{\rm ss}
    =\frac{\displaystyle\int_0^{\sqrt R}r^3e^{2r^2}(R-r^2)^m\,dr}
           {\displaystyle\int_0^{\sqrt R}r e^{2r^2}(R-r^2)^m\,dr}.
    }
    \label{eq:sm-N-radial-integral}
\end{equation}
For integral evaluation only, we may set $u=r^2$.  This is not a
change of the stochastic process; it merely gives
\begin{equation}
    N=\frac{\int_0^R u e^{2u}(R-u)^m\,du}
           {\int_0^R e^{2u}(R-u)^m\,du}.
    \label{eq:sm-N-integral-u}
\end{equation}
These integrals can be evaluated directly by numerical quadrature.

\subsection{Error-function approximation in the critical region}

To obtain an analytical expression near the Hopf point, assume
$\gamma_c>0$, $\gamma_2/\gamma_c\ll1$, and
$|\delta|\lesssim\sqrt{\gamma_c\gamma_2}$, where
$\delta=\gamma_1-\gamma_c$.  The weight in the integrals of
Eq.~\eqref{eq:sm-N-integral-u} satisfies
\begin{equation}
    e^{2u}(R-u)^m=R^m
    \exp\left[2u+m\ln\left(1-\frac uR\right)\right].
\end{equation}
Expanding on the scale that carries the probability mass gives
\begin{equation}
    e^{2u}(R-u)^m\propto
    \exp(Au-Bu^2-Cu^3+\cdots),
    \label{eq:sm-critical-weight}
\end{equation}
where
\begin{align}
    A&=2-\frac mR=\frac{\delta+2\gamma_2}{\gamma_1},\\
    B&=\frac{m}{2R^2}
      =\frac{\gamma_2(\gamma_1+\gamma_c-2\gamma_2)}{2\gamma_1^2},\\
    C&=\frac{m}{3R^3}
      =\frac{\gamma_2^2(\gamma_1+\gamma_c-2\gamma_2)}{3\gamma_1^3}.
    \label{eq:sm-critical-ABC}
\end{align}
In the leading quadratic approximation, the remote upper edge can be
extended to infinity.  The normalization integral is then
\begin{equation}
    I_0(A,B)=\int_0^\infty e^{Au-Bu^2}\,du
    =\frac{\sqrt\pi}{2\sqrt B}e^{A^2/(4B)}
    \operatorname{erfc}\left(-\frac{A}{2\sqrt B}\right).
    \label{eq:sm-I0}
\end{equation}
Differentiating with respect to $A$ gives the corresponding
error-function expression for the second radial moment:
\begin{equation}
    \boxed{
    N_{\rm G}=\partial_A\ln I_0
    =\frac{A}{2B}
    +\frac{e^{-A^2/(4B)}}{\sqrt{\pi B}\,
    \operatorname{erfc}(-A/(2\sqrt B))}.
    }
    \label{eq:sm-N-erfc}
\end{equation}
This is a leading critical approximation, not an identity for the
full compact-support distribution.

If the constant term in the critical expansion is required, the cubic
part of the exponent must also be retained.  Defining
$I_j=\partial_A^jI_0$, expansion of $e^{-Cu^3}$ gives
\begin{equation}
    N=N_{\rm G}
    -C\left(\frac{I_4}{I_0}-\frac{I_1I_3}{I_0^2}\right)+\cdots.
    \label{eq:sm-N-cubic}
\end{equation}
All $I_j$ can be obtained from $I_0$ using integration by parts:
\begin{equation}
    I_1=\frac{AI_0+1}{2B},
    \qquad
    I_{j+1}=\frac{AI_j+jI_{j-1}}{2B}\quad(j\geq1).
    \label{eq:sm-I-recurrence}
\end{equation}

\subsection{Very-near-critical expansion}

To extract the local behavior directly from the error-function
expression and its first correction, define
\begin{equation}
    \varepsilon=\sqrt{\frac{\gamma_2}{\gamma_c}},
    \qquad
    z=\frac{\delta}{\sqrt{\gamma_c\gamma_2}},
    \qquad
    t=\varepsilon u,
    \qquad
    \gamma_1=\gamma_c(1+\varepsilon z).
    \label{eq:sm-critical-scaling}
\end{equation}
For bounded $z$, the exponent on the probability-carrying scale becomes
\begin{equation}
    zt-t^2+\varepsilon H_z(t)+O(\varepsilon^2),
    \qquad
    H_z(t)=(2-z^2)t+\frac{3z}{2}t^2-\frac23t^3.
    \label{eq:sm-critical-log}
\end{equation}
Let $\langle\cdot\rangle_z$ denote expectations with respect to the
weight $e^{zt-t^2}$ on $t\geq0$.  Equations
\eqref{eq:sm-N-erfc}--\eqref{eq:sm-N-cubic} then give
\begin{align}
    N&=\varepsilon^{-1}F(z)+G(z)+O(\varepsilon),\\
    F(z)&=\frac z2+
    \frac{e^{-z^2/4}}{\sqrt\pi\operatorname{erfc}(-z/2)},
    \qquad
    G(z)=\operatorname{Cov}_z(t,H_z(t)).
    \label{eq:sm-N-scaling}
\end{align}
At $z=0$, elementary Gaussian integrals give
\begin{equation}
    \langle t\rangle_0=\frac1{\sqrt\pi},
    \qquad
    \langle t^2\rangle_0=\frac12,
    \qquad
    \langle t^3\rangle_0=\frac1{\sqrt\pi},
    \qquad
    \langle t^4\rangle_0=\frac34.
\end{equation}
Consequently,
\begin{equation}
    F(0)=\frac1{\sqrt\pi},
    \qquad
    F'(0)=\operatorname{Var}_0(t)=\frac12-\frac1\pi,
    \qquad
    G(0)=\frac12-\frac4{3\pi}.
\end{equation}
In the narrower region $\delta=O(\gamma_2)$, Taylor expansion yields
\begin{equation}
    \boxed{
    N=\sqrt{\frac{\gamma_c}{\pi\gamma_2}}
    +\left(\frac12-\frac1\pi\right)\frac{\delta}{\gamma_2}
    +\frac12-\frac4{3\pi}
    +O\left(\sqrt{\frac{\gamma_2}{\gamma_c}}\right).
    }
    \label{eq:sm-N-close-critical}
\end{equation}
The leading local slope is therefore
$(1/2-1/\pi)/\gamma_2$.

\subsection{Monotonicity and the range of the approximation}

For $\gamma_c>2\gamma_2$, the stationary second moment is strictly
increasing with $\gamma_1$.  To see this from the radial
distribution, differentiate the weight in
Eq.~\eqref{eq:sm-N-integral-u} with respect to $\gamma_1$:
\begin{equation}
    S(u)=\gamma_2\partial_{\gamma_1}\ln[e^{2u}(R-u)^m]
    =\ln(R-u)+\frac{m}{R-u}.
\end{equation}
Then
\begin{equation}
    \frac{dN}{d\gamma_1}
    =\frac1{\gamma_2}\operatorname{Cov}(u,S(u)),
    \qquad
    S'(u)=\frac{m-R+u}{(R-u)^2}.
    \label{eq:sm-radial-monotonicity}
\end{equation}
Since $m-R=\gamma_c/\gamma_2-2>0$, both $u$ and $S(u)$ are
increasing, and their covariance is positive.  This broad monotonicity
statement is distinct from the local critical expansion.  Sufficiently
far below threshold,
$N\simeq\gamma_1/(\gamma_c-\gamma_1)$, whereas above threshold in the
weak-noise saturated region,
$N\simeq(\gamma_1-\gamma_c)/(2\gamma_2)$.  The critical expansion
assumes $\gamma_c>0$; the case $\gamma_c=0$ is treated separately
below.

\section{Gain dependence of the amplitude-weighted phase diffusion}
\label{sec:sm-gain-D}

\subsection{Competition between gain noise and radial amplitude}

The amplitude-weighted rate derived below is
$D_\theta=\gamma_1/(2N)+\gamma_2/2$.  At fixed $\gamma_2$ and
$\gamma_c$, differentiation gives
\begin{equation}
    \boxed{
    \frac{dD_\theta}{d\gamma_1}
    =\frac{N-\gamma_1N'}{2N^2}
    =\frac1{2N}\left(1-\frac{d\ln N}{d\ln\gamma_1}\right).
    }
    \label{eq:sm-elasticity}
\end{equation}
Increasing occupation alone therefore does not establish decreasing
phase diffusion.  The logarithmic occupation slope must exceed unity:
the amplitude must grow relatively faster than the gain-noise
intensity.  Equality gives a locally constant rate, and a slope below
unity gives increasing phase diffusion.  This criterion applies to
the weighted rate and does not identify it with a quantum-regression
linewidth.

In the critical region, Eq.~\eqref{eq:sm-N-scaling} gives
\begin{equation}
    N'=F'(z)/\gamma_2+O((\gamma_c\gamma_2)^{-1/2}),
    \qquad F'(z)=\operatorname{Var}_z(t)>0.
\end{equation}
For bounded $z$ and $\gamma_2/\gamma_c\ll1$, $\gamma_1N'$ dominates
$N$, and hence
\begin{equation}
    \frac{dD_\theta}{d\gamma_1}
    =-\frac{F'(z)}{2F(z)^2}
    +O\left(\sqrt{\frac{\gamma_2}{\gamma_c}}\right)<0.
\end{equation}
At the deterministic threshold this specializes to
\begin{align}
    D_\theta(\gamma_c)
    &=\frac12\sqrt{\pi\gamma_c\gamma_2}+O(\gamma_2),\\
    \left.\frac{dD_\theta}{d\gamma_1}\right|_{\gamma_c}
    &=\frac12-\frac\pi4
      +O\left(\sqrt{\frac{\gamma_2}{\gamma_c}}\right).
    \label{eq:sm-D-critical-slope}
\end{align}
For example, at $\gamma_c=0.5$ and $\gamma_2=0.01$, integration of
the full radial density gives $D_\theta(\gamma_c)=0.0664704$ and a
slope of approximately $-0.2244$.  The limiting slope
$1/2-\pi/4\approx-0.2854$ shows that finite-$\gamma_2$ corrections
remain relevant at these parameters.

\subsection{Absence of linear loss}

If $\gamma_c=0$, all positive gains lie above the deterministic
threshold.  In the large-$R$ semiclassical region, evaluation of the
radial moment integral gives
\begin{equation}
    N=\frac{R+1}{2}+\text{exponentially small boundary corrections}.
\end{equation}
Consequently,
\begin{equation}
    D_\theta\simeq\frac{3\gamma_2}{2}
    -\frac{\gamma_2^2}{\gamma_1+\gamma_2},
    \qquad
    \frac{dD_\theta}{d\gamma_1}\simeq
    \frac{\gamma_2^2}{(\gamma_1+\gamma_2)^2}>0.
    \label{eq:sm-D-no-linear-loss}
\end{equation}
Both the amplitude and the weighted phase diffusion then increase
with gain.  At leading semiclassical order,
$N\simeq\gamma_1/(2\gamma_2)$ and $D_\theta\simeq3\gamma_2/2$; the
weak increase is a finite-occupation correction of order
$\gamma_2^2/\gamma_1$, not a leading first-order effect.  For
$R\leq1$, the positive compact-support density is not normalizable
and cannot be used to draw conclusions about the deep-quantum steady
state.

\subsection{Energetic interpretation and the additive contribution}

At fixed $\gamma_2$, the formula gives the lower bound
$D_\theta>\gamma_2/2$.  It does not imply that a gain scan reaches
this bound, because the gain-noise numerator changes together with
the occupation.  For example, Eq.~\eqref{eq:sm-D-no-linear-loss}
approaches $3\gamma_2/2$.  The extra contribution is generated by the
multiplicative diffusion of the two-photon channel.  A classical model
with fixed externally imposed additive noise lacks this particular
contribution, although classical multiplicative-noise models can also
generate amplitude-independent contributions.

The gain-channel power is
\begin{equation}
    \dot W=\gamma_1\omega_0(1+\langle n\rangle)
    \simeq\gamma_1\omega_0(1+N).
\end{equation}
Along a gain scan,
$d\dot W/d\gamma_1=\omega_0(1+N+\gamma_1N')$.  Whenever this is
positive, the sign of $dD_\theta/d\dot W$ is the sign in
Eq.~\eqref{eq:sm-elasticity}.  Thus the critical-region gain scan
gives a negative power--diffusion relation, whereas the
no-linear-loss semiclassical scan gives a weak positive relation.
The control path must be specified when reporting an
energy--precision relation.

\section{Derivation of the phase-diffusion coefficient (Eq.~(10) in the main text)}

\subsection{Naive computation and its divergence}

From the angular SDE~\eqref{eq:sm-dtheta-ito}, the instantaneous
variance of the phase increment is
\begin{equation}
    \operatorname{Var}(d\theta)=\frac{B_\theta(r)}{r^2}\,dt.
    \label{eq:sm-var-dtheta}
\end{equation}
A direct stationary average would give
\begin{equation}
    D_\theta^{\rm(naive)}
    =\left\langle\frac{B_\theta(r)}{r^2}\right\rangle_{\rm ss}
    =\int_0^\infty\frac{B_\theta(r)}{r^2}p_{\rm ss}(r)\,dr.
    \label{eq:sm-naive}
\end{equation}
Near the origin, $B_\theta(r)\to\gamma_1/2$, while the radial density
in Eq.~\eqref{eq:sm-pr-exact} behaves as $p_r(r)\propto r$.  The
integrand therefore behaves as $1/r$, producing a logarithmic
infrared divergence.  This is not a physical divergence of temporal
coherence; it reflects the fact that the polar angle is ill-defined
when the trajectory passes through or near the origin.

\subsection{Resolution: the arc-length increment $d\psi=r\,d\theta$}

We therefore use the regularized arc-length increment
\begin{equation}
    d\psi\equiv r\,d\theta.
    \label{eq:sm-dpsi-def}
\end{equation}
The angular SDE gives
\begin{equation}
    d\psi=r\Omega\,dt+\sqrt{B_\theta(r)}\,dW_\theta,
    \qquad
    \operatorname{Var}(d\psi)=B_\theta(r)\,dt.
    \label{eq:sm-dpsi-sde}
\end{equation}
This variance remains regular at the origin.  The corresponding
amplitude-weighted angular diffusion rate is
\begin{equation}
    \boxed{
    D_\theta\equiv
    \frac{\langle B_\theta(r)\rangle_{\rm ss}}
         {\langle r^2\rangle_{\rm ss}}.
    }
    \label{eq:sm-Dtheta-def}
\end{equation}
This is the rate defined in Eq.~(8) of the main text.
Equivalently, the long-time growth of the arc-length variance is
normalized by the stationary mean squared radius:
$\langle\psi^2(t)\rangle/\langle r^2\rangle_{\rm ss}\sim D_\theta t$.

\subsection{Explicit expression for $D_\theta$}

For the Hamiltonian used here,
\begin{equation}
    B_\theta(r)=\frac{\gamma_1}{2}+\frac{\gamma_2}{2}r^2.
    \label{eq:sm-Btheta}
\end{equation}
Substitution into Eq.~\eqref{eq:sm-Dtheta-def} yields
\begin{equation}
    \boxed{
    D_\theta=\frac{\gamma_1}{2\langle r^2\rangle_{\rm ss}}
    +\frac{\gamma_2}{2}.
    }
    \label{eq:sm-Dtheta-result}
\end{equation}
This is Eq.~(10) of the main text.  The first term expresses the
familiar suppression of phase diffusion by increasing oscillation
amplitude.  The second term originates from the multiplicative noise
associated with $\gamma_2\mathcal D(a^2)$.  It distinguishes this
channel-generated noise from a classical model with fixed externally
added additive white noise.  Its mathematical structure is not
exclusive to quantum systems: classical multiplicative noise can
generate analogous contributions.

Equation~\eqref{eq:sm-Dtheta-result} follows directly from the
angular SDE~\eqref{eq:sm-dtheta-ito} when the regularized
definition~\eqref{eq:sm-Dtheta-def} is used.  The naive expression
\eqref{eq:sm-naive} measures a different, singular bare-angle noise
rate and is not the definition used here.

\section{Relation between $\langle r^2\rangle_{\rm ss}$ and $\langle n\rangle$}
\label{sec:r2-n}

In the $P$ representation, the normally ordered occupation is
\begin{equation}
    \langle a^\dagger a\rangle
    =\langle|\alpha|^2\rangle_P
    =\langle x^2+y^2\rangle_P.
    \label{eq:app-normal-order}
\end{equation}
The normal-form coordinates satisfy $y=u$ and $x=cu+dv$, with
\begin{equation}
    c=-\frac{\gamma_2}{4\omega_0},
    \qquad
    d=\frac{\Omega}{\omega_0}
     =1+O(\gamma_2^2/\omega_0^2).
\end{equation}
Using $u=r\cos\theta$ and $v=r\sin\theta$ gives
\begin{equation}
    x^2+y^2=(1+c^2)u^2+2cd\,uv+d^2v^2.
    \label{eq:app-expand}
\end{equation}
After stochastic averaging, the stationary distribution is uniform in
the fast angular coordinate to the order retained.  Hence
\begin{equation}
    \langle uv\rangle_\theta=0,
    \qquad
    \langle u^2\rangle_\theta=\langle v^2\rangle_\theta
    =\frac12\langle r^2\rangle_\theta.
    \label{eq:app-isotropy}
\end{equation}
Substitution yields
\begin{equation}
    \langle x^2+y^2\rangle
    =\frac{1+c^2+d^2}{2}\langle r^2\rangle.
\end{equation}
Since $c^2=O(\gamma_2^2/\omega_0^2)$ and
$d^2=1+O(\gamma_2^2/\omega_0^2)$, the prefactor is unity at the
order retained in the normal-form reduction.  Therefore,
\begin{equation}
    \boxed{
    \langle n\rangle=\langle r^2\rangle_{\rm ss}
    }
    \label{eq:app-n-r2}
\end{equation}
at this order, which is the correspondence used in the main text.

\section{Phase definition for the quantum van der Pol oscillator}
\label{sec:phase-def}

We use a stochastic normal form to define the phase of the quantum
van der Pol oscillator, similarly to Ref.~\cite{Kato2019}.  The
definition in Ref.~\cite{Kato2019} relies on the deterministic
limit-cycle dynamics and therefore does not directly apply to the
noise-induced regime below the deterministic Hopf threshold.  The
normal-form phase used here provides a unified variable on both sides
of the threshold within the stated semiclassical approximation.
Alternative phase definitions based on the Koopman
operator~\cite{kato2022definition} and Lie-algebraic
reduction~\cite{Hasegawa24lie} have also been proposed; a detailed
comparison is beyond the scope of this work.

\section{Deep-quantum coherence in the low-excitation limit}
\label{sec:sm-deep-quantum}

The semiclassical phase description is not applicable in the deep
quantum regime.  We therefore characterize temporal coherence by
\begin{equation}
    G^{(1)}(\tau)
    =\langle a^\dagger(\tau)a(0)\rangle_{\rm ss},
    \qquad
    |G^{(1)}(\tau)|\sim e^{-\Gamma_{G^{(1)}}\tau}
    \quad (\tau\to\infty).
    \label{eq:sm-deep-G1}
\end{equation}
The Hamiltonian is $H=\omega_0a^\dagger a$ throughout this section,
and the input power remains
\begin{equation}
    \dot W=\gamma_1\omega_0(1+\langle n\rangle_{\rm ss}),
    \qquad n=a^\dagger a.
    \label{eq:sm-deep-power}
\end{equation}
The purpose of the low-excitation approximation is to explain the
parameter dependence of $\Gamma_{G^{(1)}}$, rather than to replace
the full Liouvillian calculations presented in the main text.

\subsection{First-order coherence in the Fock basis}

To express the two-time correlation in the Fock basis, we introduce
the auxiliary operator
\begin{equation}
    X(0)=a\rho_{\rm ss},
    \qquad
    X(\tau)=e^{\mathcal L\tau}X(0),
\end{equation}
so that
\begin{equation}
    G^{(1)}(\tau)=\operatorname{Tr}[a^\dagger X(\tau)].
    \label{eq:sm-deep-X}
\end{equation}
The steady state is diagonal in the Fock basis,
$\rho_{\rm ss}=\sum_n p_n|n\rangle\langle n|$, and hence
\begin{equation}
    a\rho_{\rm ss}
    =\sum_{n\geq 1}p_n\sqrt n\,|n-1\rangle\langle n|.
\end{equation}
Thus, the construction of the correlation function converts the
stationary populations into coherences between adjacent Fock states.
We emphasize that $a\rho_{\rm ss}$ is a non-diagonal auxiliary
operator, not the density matrix produced by an actual photon-
subtraction measurement.

In the basis $|n\rangle\langle n+1|$, we define
\begin{equation}
    v_n(\tau)=\langle n|X(\tau)|n+1\rangle .
\end{equation}
The initial condition and the coherence function are
\begin{equation}
    v_n(0)=\sqrt{n+1}\,p_{n+1},
    \qquad
    G^{(1)}(\tau)=\sum_n\sqrt{n+1}\,v_n(\tau).
    \label{eq:sm-deep-vn}
\end{equation}
These components form a closed one-photon coherence sector,
$\dot{\mathbf v}=\mathcal L_1\mathbf v$.  The Hamiltonian contributes
a common factor $e^{i\omega_0\tau}$ to $G^{(1)}$ for the time
ordering used here.  The dissipative part of $\mathcal L_1$ couples
and damps the different components $v_n$.  In the full numerical
calculation, $\Gamma_{G^{(1)}}$ is obtained as $-\operatorname{Re}
\lambda_{\rm lead}$, where $\lambda_{\rm lead}$ is the eigenvalue of
this sector with the largest real part.  The input power is obtained
independently from the stationary populations $p_n$.

This separation is important: $\dot W$ depends on a moment of the
stationary populations, whereas $\Gamma_{G^{(1)}}$ is a spectral
property of the one-photon coherence sector.  Matching the input
power therefore does not, in general, fix the coherence decay rate.

\subsection{Two-level limit and its limitation}

The simplest physical picture is obtained by retaining only
$|0\rangle$ and $|1\rangle$.  The correctly truncated photon
operators are
\begin{equation}
    a=|0\rangle\langle1|=\sigma_-,
    \qquad
    a^\dagger=|1\rangle\langle0|=\sigma_+.
\end{equation}
Since $a^2=0$ in this subspace, two-photon loss disappears exactly.
The remaining model is a two-level emitter with incoherent pumping
and loss.  Its steady-state populations and input power are
\begin{equation}
    p_1=\frac{\gamma_1}{\gamma_1+\gamma_c},
    \qquad
    p_0=\frac{\gamma_c}{\gamma_1+\gamma_c},
\end{equation}
\begin{equation}
    \dot W=\gamma_1\omega_0(1+p_1)
    =\gamma_1\omega_0
    \frac{\gamma_c+2\gamma_1}{\gamma_c+\gamma_1}.
    \label{eq:sm-twolevel-power}
\end{equation}

Because $a\rho_{\rm ss}=p_1|0\rangle\langle1|$, the coherence
function follows the optical dipole coherence $X_{01}$:
\begin{equation}
    \dot X_{01}
    =\left(i\omega_0-\frac{\gamma_1+\gamma_c}{2}\right)X_{01},
    \qquad X_{01}(0)=p_1.
\end{equation}
Consequently,
\begin{equation}
    G^{(1)}(\tau)
    =p_1 e^{i\omega_0\tau}
    e^{-(\gamma_1+\gamma_c)\tau/2},
    \qquad
    \Gamma_{G^{(1)}}^{(2{\rm lvl})}
    =\frac{\gamma_1+\gamma_c}{2}.
    \label{eq:sm-twolevel-G1}
\end{equation}
The optical-coherence decay rate is one half of the population
relaxation rate $\gamma_1+\gamma_c$, giving the usual relation
$T_2=2T_1$ in the absence of additional pure dephasing.  Increasing
$\gamma_1$ at fixed $\gamma_c$ raises both $\dot W$ and
$\Gamma_{G^{(1)}}$.  However, this strict two-level truncation cannot
describe the nonlinear-loss pathway because it removes $\gamma_2$
from the model.  The lowest truncation that retains this channel
must also include $|2\rangle$.

\subsection{Stationary populations and elimination of $|2\rangle$}

In the three-level subspace $\{|0\rangle,|1\rangle,|2\rangle\}$,
\begin{equation}
    a=|0\rangle\langle1|+\sqrt2\,|1\rangle\langle2|,
    \qquad
    a^2=\sqrt2\,|0\rangle\langle2|.
\end{equation}
The population equations are
\begin{align}
    \dot p_0&=-\gamma_1p_0+\gamma_cp_1+2\gamma_2p_2,\\
    \dot p_1&=\gamma_1p_0-(2\gamma_1+\gamma_c)p_1
                 +2\gamma_cp_2,\\
    \dot p_2&=2\gamma_1p_1-2(\gamma_c+\gamma_2)p_2.
    \label{eq:sm-threelevel-populations}
\end{align}
The two-photon transition $|2\rangle\to|0\rangle$ has rate
$2\gamma_2$ because $\langle2|a^{\dagger2}a^2|2\rangle=2$.

When $\gamma_c+\gamma_2$ is sufficiently large, the weakly populated
intermediate level can be eliminated by setting $\dot p_2\simeq0$:
\begin{equation}
    p_2\simeq\frac{\gamma_1}{\gamma_c+\gamma_2}p_1.
    \label{eq:sm-p2-ad}
\end{equation}
A small stationary $p_2$ therefore requires
$\gamma_1/(\gamma_c+\gamma_2)\ll1$.  Substitution into the remaining
population equations yields an effective loss channel
$|1\rangle\to|0\rangle$ with rate
\begin{equation}
    \kappa_2=\frac{2\gamma_1\gamma_2}{\gamma_c+\gamma_2},
    \qquad
    \dot p_1\simeq\gamma_1p_0-(\gamma_c+\kappa_2)p_1.
    \label{eq:sm-kappa2}
\end{equation}
The underlying sequence is
$|1\rangle\xrightarrow{2\gamma_1}|2\rangle
\xrightarrow{2\gamma_2}|0\rangle$.  The denominator in $\kappa_2$
also accounts for the competing return process
$|2\rangle\to|1\rangle$ through linear loss.  In particular,
$\kappa_2\to2\gamma_1$ as $\gamma_2\to\infty$: strong two-photon loss
does not simply disappear, but acts as an effective single-excitation
loss controlled by $\gamma_1$.

Within the three-level truncation, the stationary populations can be
written compactly as
\begin{align}
    p_0&=\frac{\gamma_c(\gamma_c+\gamma_2)+2\gamma_1\gamma_2}{D},\\
    p_1&=\frac{\gamma_1(\gamma_c+\gamma_2)}{D},
    \qquad
    p_2=\frac{\gamma_1^2}{D},
    \label{eq:sm-threelevel-stationary}
\end{align}
where
\begin{equation}
    D=\gamma_c^2+\gamma_1^2+\gamma_c\gamma_1
      +\gamma_c\gamma_2+3\gamma_1\gamma_2.
    \label{eq:sm-threelevel-D}
\end{equation}
These expressions are exact for the stationary three-level model;
their approximation to the full oscillator consists of neglecting
all levels with $n\geq3$.

\subsection{Input power in the three-level approximation}

The mean occupation is
\begin{equation}
    \langle n\rangle_{\rm ss}=p_1+2p_2
    =\frac{\gamma_1(\gamma_c+\gamma_2+2\gamma_1)}{D},
\end{equation}
and hence
\begin{equation}
    \dot W\simeq\gamma_1\omega_0\left[
    1+\frac{\gamma_1(\gamma_c+\gamma_2+2\gamma_1)}{D}
    \right].
    \label{eq:sm-threelevel-W}
\end{equation}
To make the large-$\gamma_2$ behavior explicit, define
$D_0=\gamma_c+3\gamma_1$.  Expansion in $1/\gamma_2$ gives
\begin{equation}
    \dot W\simeq\gamma_1\omega_0\left[
    1+\frac{\gamma_1}{D_0}
    +\frac{\gamma_1^2(4\gamma_c+5\gamma_1)}
           {\gamma_2D_0^2}
    +O(\gamma_2^{-2})\right].
    \label{eq:sm-threelevel-W-series}
\end{equation}
In particular,
\begin{equation}
    \dot W_\infty
    =\lim_{\gamma_2\to\infty}\dot W
    =\gamma_1\omega_0
    \frac{\gamma_c+4\gamma_1}{\gamma_c+3\gamma_1}.
    \label{eq:sm-threelevel-Winf}
\end{equation}
Without expanding in $1/\gamma_2$, differentiation of
Eq.~(\ref{eq:sm-threelevel-W}) gives
\begin{equation}
    \frac{\partial\dot W}{\partial\gamma_2}
    =-\frac{\gamma_1^3\omega_0(4\gamma_c+5\gamma_1)}{D^2}<0.
    \label{eq:sm-threelevel-dWdg2}
\end{equation}
Thus, within the three-level approximation, increasing the nonlinear
loss at fixed $\gamma_1,\gamma_c$ always reduces the input power.

\subsection{Coherence-sector dynamics and adiabatic elimination}

A small stationary population $p_2$ alone does not ensure an accurate
coherence decay rate.  The coherence sector must be treated
separately.  We define $x(\tau)=X_{01}(\tau)$ and
$y(\tau)=X_{12}(\tau)$.  After factoring out the common free
evolution $e^{i\omega_0\tau}$, their dissipative evolution is
\begin{equation}
    \frac{d}{d\tau}
    \begin{pmatrix}x\\y\end{pmatrix}
    =
    \begin{pmatrix}
        -A & \sqrt2\,\gamma_c\\
        \sqrt2\,\gamma_1 & -B
    \end{pmatrix}
    \begin{pmatrix}x\\y\end{pmatrix},
    \label{eq:sm-threelevel-coherence}
\end{equation}
with
\begin{equation}
    A=\frac{3\gamma_1+\gamma_c}{2},
    \qquad
    B=\gamma_1+\frac32\gamma_c+\gamma_2.
    \label{eq:sm-threelevel-A-B}
\end{equation}
In this truncation,
\begin{equation}
    G^{(1)}(\tau)=e^{i\omega_0\tau}[x(\tau)+\sqrt2\,y(\tau)],
\end{equation}
with initial conditions
\begin{equation}
    x(0)=p_1,
    \qquad
    y(0)=\sqrt2\,p_2,
\end{equation}
so that $G^{(1)}(0)=p_1+2p_2=\langle n\rangle_{\rm ss}$, as required.
The two eigenvalues of the matrix in
Eq.~(\ref{eq:sm-threelevel-coherence}) determine the transient and
asymptotic decay.  The slowest mode gives
\begin{equation}
    \Gamma_3
    =\frac{A+B-\sqrt{(B-A)^2+8\gamma_1\gamma_c}}{2}.
    \label{eq:sm-threelevel-Gamma}
\end{equation}
This is exact for the three-level coherence sector, but not for the
full Fock space.

When $B$ is sufficiently large compared with the slow coherence
rate, $y$ follows $x$ adiabatically.  Setting $\dot y\simeq0$ gives
\begin{equation}
    y\simeq\frac{\sqrt2\gamma_1}{B}x,
    \qquad
    \dot x\simeq\left(-A+\frac{2\gamma_1\gamma_c}{B}\right)x.
\end{equation}
The resulting approximation to the coherence decay rate is
\begin{equation}
    \boxed{
    \Gamma_{G^{(1)}}^{\rm(ad)}
    \simeq
    \frac{3\gamma_1+\gamma_c}{2}
    -\frac{2\gamma_1\gamma_c}
    {\gamma_2+\gamma_1+\frac32\gamma_c}
    }.
    \label{eq:sm-deep-Gamma-ad}
\end{equation}
It approaches $(3\gamma_1+\gamma_c)/2$ as $\gamma_2\to\infty$.
Two distinct conditions should be distinguished here.  Population
elimination requires $\gamma_1/(\gamma_c+\gamma_2)\ll1$, whereas
coherence elimination requires the fast coherence scale $B$ to be
well separated from the slow mode.  In addition, coherences
involving levels $n\geq3$ can contribute in the full model.

\subsection{Origin of the opposite pathway responses}

Along the nonlinear-loss pathway, Eq.~(\ref{eq:sm-deep-Gamma-ad})
gives
\begin{equation}
    \frac{\partial\Gamma_{G^{(1)}}^{\rm(ad)}}{\partial\gamma_2}
    =\frac{2\gamma_1\gamma_c}
    {\left(\gamma_2+\gamma_1+\frac32\gamma_c\right)^2}>0.
    \label{eq:sm-deep-dGammadg2}
\end{equation}
Together with Eq.~(\ref{eq:sm-threelevel-dWdg2}), this yields
\begin{equation}
    \left.\frac{d\Gamma_{G^{(1)}}}{d\dot W}\right|_{\gamma_2}
    =\frac{\partial\Gamma_{G^{(1)}}/\partial\gamma_2}
           {\partial\dot W/\partial\gamma_2}<0.
    \label{eq:sm-deep-slope-g2}
\end{equation}
Thus, increasing $\gamma_2$ strengthens the effective
single-excitation loss, lowers $\dot W$, and accelerates one-photon
coherence decay.  Conversely, moving toward higher input power by
reducing $\gamma_2$ reduces the coherence decay rate.

Along the gain pathway, direct differentiation gives
\begin{equation}
    \frac{\partial\Gamma_{G^{(1)}}^{\rm(ad)}}{\partial\gamma_1}
    =\frac32-
    \frac{2\gamma_c(\gamma_2+\frac32\gamma_c)}
    {\left(\gamma_2+\gamma_1+\frac32\gamma_c\right)^2},
    \label{eq:sm-deep-dGammadg1}
\end{equation}
which is positive in the large-$\gamma_2$ regime where the adiabatic
approximation is used.  The corresponding input-power response,
obtained from Eq.~(\ref{eq:sm-threelevel-W-series}), is
\begin{align}
    \frac{\partial(\dot W/\omega_0)}{\partial\gamma_1}
    ={}&1+\frac{2\gamma_1\gamma_c+3\gamma_1^2}{D_0^2}
    \notag\\
    &+\frac{2\gamma_1^2
    (6\gamma_c^2+16\gamma_c\gamma_1+15\gamma_1^2)}
    {\gamma_2D_0^3}>0.
    \label{eq:sm-deep-dWdg1}
\end{align}
Consequently,
\begin{equation}
    \left.\frac{d\Gamma_{G^{(1)}}}{d\dot W}\right|_{\gamma_1}>0,
    \label{eq:sm-deep-slope-g1}
\end{equation}
in the same asymptotic regime.  The opposite signs of
Eqs.~(\ref{eq:sm-deep-slope-g2}) and
(\ref{eq:sm-deep-slope-g1}) do not require the two control
parameters to affect $\Gamma_{G^{(1)}}$ in opposite directions.
Instead, the opposite responses of $\dot W$ to $\gamma_1$ and
$\gamma_2$ reverse the sign of the energy--coherence slope.  This
provides a low-excitation explanation of pathway dependence without
invoking a semiclassical phase variable.

\subsection{Numerical benchmarks and range of validity}

Table~\ref{tab:sm-deep-benchmark} compares the low-excitation
approximations with the full oscillator model.  The full results use
a 24-level Fock cutoff, and all quoted values have been checked
against a 36-level calculation.  We fix $\gamma_c=0.5$.

\begin{table}[h]
\centering
\caption{Numerical assessment of the three-level and adiabatic
approximations.  $\Gamma_{\rm full}$ denotes the asymptotic decay
rate obtained from the full truncated Liouvillian.}
\label{tab:sm-deep-benchmark}
\begin{tabular}{cccccc}
\toprule
$\gamma_1$ & $\gamma_2$ & $p_2$ (full) & $p_2$ (three-level)
& $\Gamma_{\rm full}$ & $\Gamma_{G^{(1)}}^{\rm(ad)}$\\
\midrule
0.05 & 10  & 0.000367 & 0.000369 & 0.319569 & 0.320370\\
0.50 & 10  & 0.011647 & 0.012048 & 0.889953 & 0.955556\\
0.50 & 50  & 0.002463 & 0.002481 & 0.975640 & 0.990244\\
0.50 & 100 & 0.001241 & 0.001245 & 0.987661 & 0.995062\\
\bottomrule
\end{tabular}
\end{table}

The three-level approximation estimates $p_2$ accurately throughout
these examples, but the accuracy of the coherence decay rate depends
on the additional coherence-elimination condition.  For example, at
$\gamma_1=0.50$ and $\gamma_2=10$, $p_2$ is only about one percent,
whereas $\Gamma_{G^{(1)}}^{\rm(ad)}$ still differs from the full
result by approximately seven percent.  The agreement improves at
weak gain and as $\gamma_2$ increases.  The full Liouvillian
calculation therefore provides the main numerical evidence, while
the approximate formulas explain the trends and their physical
origin.

Finally, the time traces of $g^{(1)}(\tau)=G^{(1)}(\tau)/G^{(1)}(0)$
shown in the main text are obtained by full Lindblad time evolution.
They are not constructed by assuming a single exponential for the
entire transient.  The rate $\Gamma_{G^{(1)}}$ controls only the
long-time asymptotic envelope.

\end{document}